\documentclass[journal]{IEEEtran}
\usepackage[T1]{fontenc}
\usepackage{amsmath,amssymb,amsthm}
\usepackage{graphicx}
\usepackage{booktabs}
\usepackage{multirow}
\usepackage{xcolor}
\usepackage{tikz}
\usetikzlibrary{arrows.meta,shadows,fit,backgrounds}
\definecolor{updblue}{HTML}{1F5FA8}
\definecolor{promptred}{HTML}{D62728}
\definecolor{dsgreen}{HTML}{1A9641}
\usepackage{cite}
\usepackage[hidelinks]{hyperref}
\graphicspath{{figures/}}
\newtheorem{proposition}{Proposition}

\newcommand{\bmu}{\boldsymbol{\mu}}
\newcommand{\blam}{\boldsymbol{\lambda}}
\newcommand{\G}{\mathbf{G}}

\begin{document}
\bstctlcite{IEEEexample:BSTcontrol}

\title{DS-MLAA: Resolving Crosstalk and Scale Ambiguity in Joint Activity--Attenuation PET Reconstruction}

\author{Satyam~Tiwari, Sushil~Sharma, Eryk~Czerwi\'nski, Catalina~Curceanu,
Manish~Das, Kavya~Valsan~Eliyan, Sharareh~Jalali, Krzysztof~Kacprzak, Tevfik~Kaplanoglu, {\L}ukasz~Kap{\l}on,
Kamila~Kasperska, Aleksander~Khreptak, Grzegorz~Korcyl, Tomasz~Kozik, Karol~Kubat, Deepak~Kumar,
Sumit~Kumar~Kundu, Edward~Lisowski, Filip~Lisowski, Justyna~M\k{e}drala-Sowa, Wiktor~Mryka,
Szymon~Nied\'zwiecki, Piyush~Pandey, Anand~Pandey, Alessio~Porcelli, Bart{\l}omiej~Rachwa{\l}, Martin~R\"adler,
Magdalena~Skurzok, Tomasz~Szumlak, Pooja~Tanty, Keyvan~Tayefi~Ardebili, Anoop~Kunimmal~Venadan,
Ewa~{\L}ucja~St\k{e}pie\'n, and Pawe{\l}~Moskal

\thanks{Manuscript received November 2026. This work was supported by the National Science Centre of Poland through
grants MAESTRO no.~2021/42/A/ST2/00423, OPUS no.~2021/43/B/ST2/02150, OPUS24+LAP no.~2022/47/I/NZ7/03112, and
SONATA no.~2023/50/E/ST2/00574; the Ministry of Science and Higher Education through grants no.~IAL/SP/596235/2023 and SPUB/SP/627733/2025;
and the SciMat and qLife Priority Research Areas budget under the program Excellence Initiative -- Research
University at Jagiellonian University. We acknowledge support from the European Union within the Horizon Europe
Framework Programme (ERC Advanced Grant POSITRONIUM no.~101199807). We acknowledge the Polish high-performance
computing infrastructure PLGrid (HPC Center: ACK Cyfronet AGH) for providing computer facilities and support within
computational grant no.~PLG/2026/020149. \emph{(Corresponding author: Satyam Tiwari, e-mail: satyam.tiwari@doctoral.uj.edu.pl.)}}

\thanks{All authors except those listed below are with the Faculty of Physics, Astronomy and Applied Computer
Science, Jagiellonian University, 30-348 Krak\'ow, Poland, with the Total-Body Jagiellonian-PET Laboratory,
Jagiellonian University, Krak\'ow, Poland, and with the Center for Theranostics, Jagiellonian University, 31-034
Krak\'ow, Poland.}
\thanks{C.~Curceanu is with Laboratori Nazionali di Frascati, INFN, 00044 Frascati, Italy.}
\thanks{E.~Lisowski and F.~Lisowski are with the Faculty of Mechanical Engineering, PK Krak\'ow University of Technology, al.~Jana Paw{\l}a II 37, 31-864 Krak\'ow, Poland.}
\thanks{B.~Rachwa{\l} and T.~Szumlak are with AGH University of Krakow, 30-059 Krak\'ow, Poland.}
\thanks{A.~Porcelli is also with the Center of Astronomical Research, Technology, Education, and Outreach,
Universidad de Antofagasta, 1240000 Antofagasta, Chile.}}

\markboth{IEEE Transactions on Medical Imaging}{Tiwari \MakeLowercase{\textit{et al.}}: DS-MLAA}

\maketitle

\begin{abstract}
Joint maximum-likelihood reconstruction of activity and attenuation from positron emission tomography data
suffers from activity--attenuation crosstalk and, even with time of flight, from an undetermined global
attenuation scale. In plastic-scintillator scanners, many 511~keV photons Compton-scatter in one detector module
and are detected in another. The probability that the scattered photon reaches the second module depends on the
attenuation along its path, not on the activity. We add these detector-scatter events to
joint reconstruction as a second Poisson likelihood term. A Fisher-information analysis shows that, under three
assumptions, the extended problem has a locally unique solution without time-of-flight information,
including the attenuation outside the activity. Reconstructions with and without detector scatter, each with and
without time of flight, were compared in Monte Carlo simulations of the Modular J-PET scanner with a
cylindrical phantom and the adult male reference trunk of the International Commission on
Radiological Protection. Without time of flight, detector scatter lowered the root-mean-square attenuation error
from 0.079 to 0.022~cm$^{-1}$ in the cylinder and from 0.086 to 0.030~cm$^{-1}$ in the trunk; the reduction was
significant over ten low-count realizations. It removed false attenuation outside the body; five initial maps led to
the same attenuation. With time of flight, the attenuation error changed by at most 0.0011~cm$^{-1}$ between 200 and
1000~ps, and the improvement persisted when detector spatial resolution was modeled. Under these
assumptions, detector scatter gives joint reconstruction a locally unique solution without additional projections per iteration,
enabling attenuation correction from emission data alone.
\end{abstract}


% =====================================================================================================
\section{Introduction}
\IEEEPARstart{A}{ttenuation} correction is required for quantitative PET. On PET/CT and PET/MR scanners it relies on
a second imaging modality. The CT scan adds radiation dose~\cite{xia2012,huang2009}, which matters most for
pediatric patients~\cite{pearce2012}, and patient motion between the two scans misregisters the attenuation map and causes
artifacts~\cite{gould2007}. Stand-alone PET scanners without CT or MR have no anatomical map at
all~\cite{moskal2024brain,berker2016}. Estimating the attenuation
from the emission data themselves has therefore been studied for more than two
decades~\cite{berker2016,nuyts1999,rezaei2012,mehranian2015,rezaei2018}. The maximum-likelihood activity and
attenuation (MLAA) algorithm~\cite{nuyts1999} alternates an emission update of the activity $\blam$ with a
transmission-type update of the attenuation $\bmu$. However, without time-of-flight (TOF) information, the emission
data do not determine the two unknowns separately. Errors in activity and attenuation compensate each other
(crosstalk), and the attenuation of regions without activity is poorly constrained~\cite{nuyts1999,berker2016}.
TOF removes most of the crosstalk~\cite{rezaei2012}. However, TOF data determine the attenuation sinogram only up
to a constant~\cite{defrise2012}. This constant scales all attenuation correction factors by the same amount (it is not a rescaling of
$\mu$), and it
must be fixed by prior knowledge. Other approaches use external information. CT-based attenuation
correction~\cite{kinahan1998} and MR-based tissue classification~\cite{martinezmoller2009} need a second modality,
and MR-based maps are limited for bone and lung~\cite{berker2016}. Transmission-based MLAA with an external positron
source (TX-MLAA) separates emission and transmission events by TOF and avoids the crosstalk~\cite{mollet2012}, but
it needs additional hardware and an extra source. Here we introduce DS-MLAA, a method that obtains the same kind of
transmission information from the scanner's own Compton-scattered photons, without additional hardware, dose or
acquisition time.

\begin{figure*}[t]
\centering
\begin{tabular}[b]{@{}c@{}}\includegraphics[height=5.0cm]{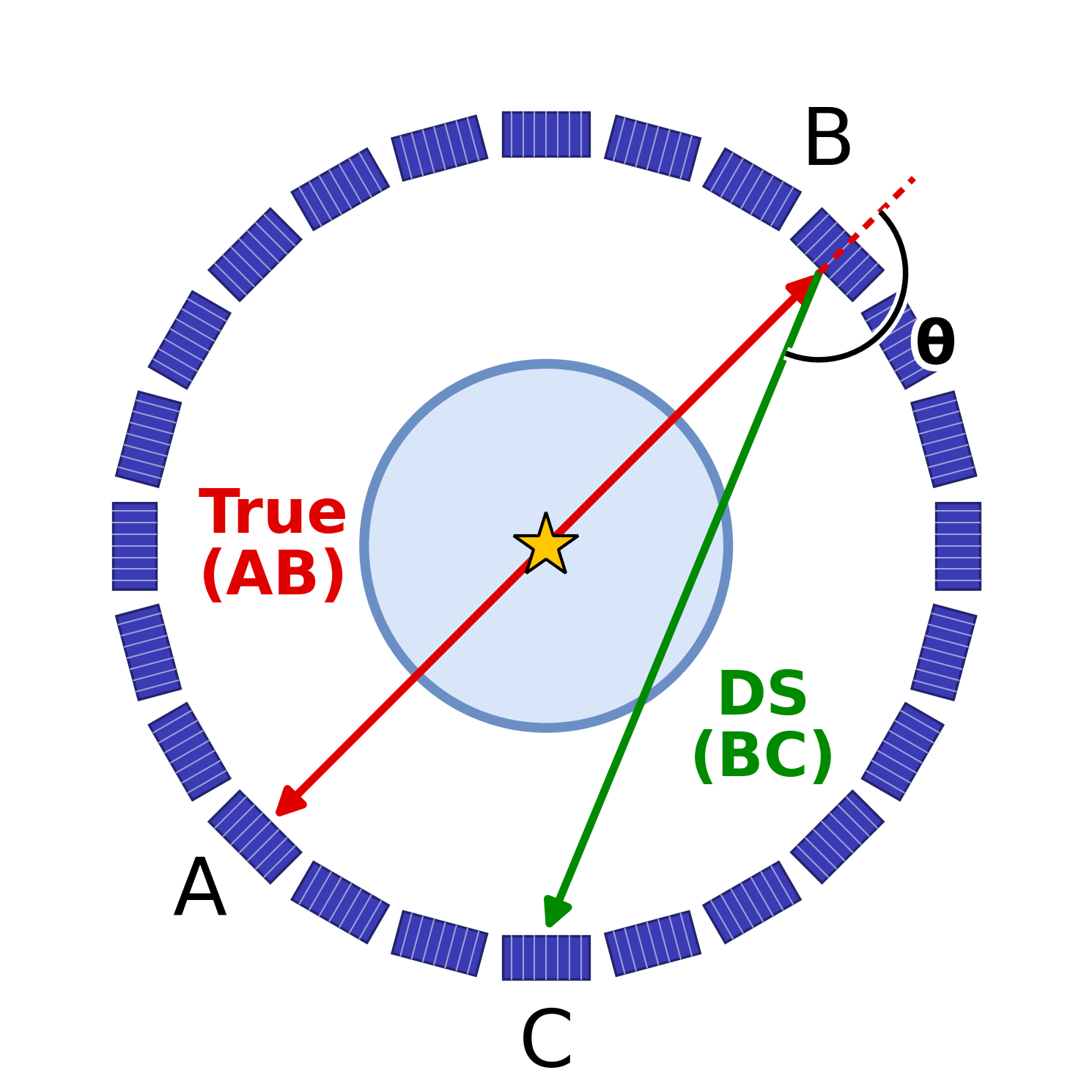}\\[-1pt]{\footnotesize (a)}\end{tabular}\hfill
\begin{tabular}[b]{@{}c@{}}\includegraphics[height=5.0cm]{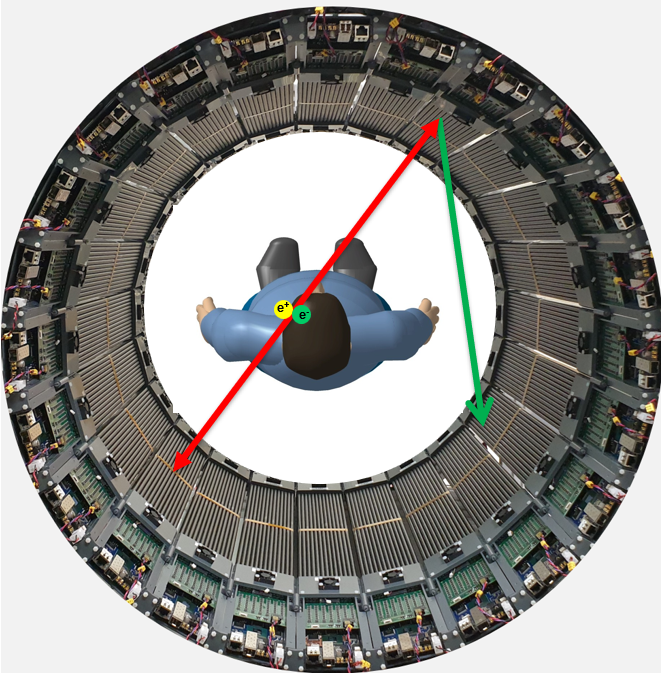}\\[-1pt]{\footnotesize (b)}\end{tabular}\hfill
\begin{tabular}[b]{@{}c@{}}\resizebox{!}{5.0cm}{\begin{tikzpicture}[font=\footnotesize, >=Stealth,
  card/.style={rounded corners=4pt, line width=0.9pt, align=center, inner sep=4pt, text width=2.6cm,
               minimum height=0.95cm, drop shadow={shadow xshift=0.6pt, shadow yshift=-0.8pt, opacity=0.25}},
  prompt/.style={card, draw=promptred, top color=white, bottom color=promptred!18},
  dsbox/.style={card, draw=dsgreen, top color=white, bottom color=dsgreen!18},
  upd/.style={card, draw=updblue, top color=white, bottom color=updblue!16},
  outb/.style={card, draw=black!70, top color=white, bottom color=black!8, text width=2.0cm, minimum height=0.7cm},
  arr/.style={-{Stealth[length=2.4mm]}, line width=1.1pt}]
  \node[prompt] (P) at (0, 4.6)    {\textbf{Prompts AB}\\[-1pt]$\mathbf y$, list-mode};
  \node[dsbox]  (D) at (3.4, 4.6)  {\textbf{DS events BC}\\[-1pt]$\mathbf y^{\mathrm{DS}}$, energy $E_B$};
  \node[dsbox, text width=2.6cm, minimum height=0.6cm] (K) at (3.4, 3.35) {$\kappa=\langle\mu_{\mathrm w}(E')/\mu_{\mathrm w}(511)\rangle$};
  \node[upd] (L) at (0, 2.0)   {\textbf{Activity update}\\[-1pt](TOF-)MLEM\\[-1pt]{\scriptsize($\boldsymbol\mu$ fixed)}};
  \node[upd] (M) at (3.4, 2.0) {\textbf{Attenuation update}\\[-1pt]prompts $+\,\gamma\,$DS\\[-1pt]{\scriptsize($\boldsymbol\lambda$ fixed, $4\times$)}};
  \node[outb] (O) at (1.7, -0.6) {$\hat{\boldsymbol\lambda},\ \hat{\boldsymbol\mu}$};
  \draw[arr, promptred] (P) -- (L);
  \draw[arr, promptred] (P.south east) to[out=-40, in=140] (M.north west);
  \draw[arr, dsgreen] (D) -- (K);
  \draw[arr, dsgreen] (K) -- (M);
  \draw[arr, updblue] ([yshift=5pt]L.east) -- node[above] {$\boldsymbol\lambda$} ([yshift=5pt]M.west);
  \draw[arr, updblue] ([yshift=-5pt]M.west) -- node[below] {$\boldsymbol\mu$} ([yshift=-5pt]L.east);
  \draw[arr, black!55, rounded corners=6pt] (M.south) -- (3.4, 0.45) -- node[below, pos=0.22, inner sep=2pt]
       {\scriptsize median $3^3$} node[below, pos=0.78, inner sep=2pt] {\scriptsize next iteration} (0, 0.45) -- (L.south);
  \draw[arr, black!70] (1.7, 0.45) -- (O.north);
  \begin{scope}[on background layer]
    \node[draw=updblue!50, dashed, rounded corners=6pt, fit=(L)(M), inner sep=6pt] {};
  \end{scope}
\end{tikzpicture}}\\[-1pt]{\footnotesize (c)}\end{tabular}
\caption{(a) Schematic diagram of the two event types used in DS-MLAA: a true coincidence AB of the two
annihilation photons (red), which carries both activity and attenuation information, and a detector-scatter
(DS) event BC (green), in which the photon scattered by the angle $\theta$ (from its forward direction, dashed) in module B crosses the patient with
energy $E'=511~\mathrm{keV}-E_B$ and is detected in module C (by Compton scattering or photoelectric absorption); its survival along
B$\to$C gives a transmission measurement that does not depend on where the activity is, and A need not be detected. (b) The modular J-PET scanner (24 modules
of plastic-scintillator strips) with a patient: a positron annihilates with an electron ($e^+e^-$) into two
back-to-back 511~keV photons (red); one of them Compton-scatters in a module and is detected in a second module
(green). (c) DS-MLAA: each iteration alternates a (TOF-)MLEM activity update (attenuation fixed) and four attenuation
updates that use the prompts and, with weight $\gamma$, the DS events (a single mean energy scale
$\kappa$ from the measured $E_B$)}
\label{fig:concept}
\end{figure*}

The Jagiellonian PET (J-PET) tomograph is built from long plastic-scintillator strips read out at both
ends~\cite{moskal2014single,moskal2016time,niedzwiecki2017}. Its modular total-body version offers a cost-effective
large axial field of view (FOV)~\cite{moskal2020petclin,moskal2021nema}. The J-PET readout records every interaction above
a low threshold without a hardware trigger, which has enabled positronium
imaging~\cite{moskal2019natrev,moskal2019feas,moskal2021sciadv,moskal2024brain} and precision studies of positronium
decays~\cite{moskal2021cpt,chug2026,Kasperska2025Attenuation}. In plastic scintillators, 511~keV photons interact mainly by Compton scattering. A
photon can therefore scatter in one detector module (B), deposit an energy $E_B$ there, and be detected in a second
module (C). Depending on the scattering angle, the segment B$\to$C passes through the patient or misses it
(Fig.~\ref{fig:concept}(a)). We call such a pair of interactions of one photon a detector-scatter (DS) event. It
defines a line B$\to$C along which a photon of known reduced energy $E'=511~\mathrm{keV}-E_B$ traveled. The
probability that this photon reaches C depends on the attenuation along the line, not on where the activity is. DS
events therefore form a transmission measurement acquired together with the emission scan (Fig.~\ref{fig:concept}).
Like the lutetium background of LSO scanners~\cite{rothfuss2014,sari2025}, they need no external source. In a
feasibility study with the modular J-PET~\cite{tiwari2025}, DS events made up about half of the recorded
coincidences, and an attenuation map was reconstructed from them by filtered back-projection of their ratio to a
blank scan. That approach needs a blank scan and does not use the emission data jointly, so it leaves the
activity--attenuation crosstalk unresolved. Here we add the DS events to joint maximum-likelihood reconstruction, so
that both event types inform the attenuation and the blank is approximated by one fitted constant.

This paper makes four contributions. (i) We formulate DS-MLAA, a joint likelihood of prompt and DS events with an
energy scale $\kappa$ for the DS photons and a weight $\gamma$, with and without TOF. (ii) Following the
Fisher-information analysis of~\cite{rezaei2012}, we show that, under three stated assumptions, the DS term makes the
Fisher information of the joint problem nonsingular. The solution for $(\blam,\bmu)$ is then locally
unique~\cite{rothenberg1971}, including the attenuation outside the activity. (iii) We evaluate the four methods
MLAA, DS-MLAA, TOF-MLAA and DS-TOF-MLAA on two phantoms with respect to convergence and initialization, noise, count
level, timing resolution, detector spatial resolution, and the parameters $\gamma$ and $\kappa$. (iv) We provide a
list-mode GPU implementation and show that the DS term needs no additional projections per iteration.

Section~\ref{sec:theory} derives the data model and the identifiability result, Section~\ref{sec:methods} describes
the simulations, Section~\ref{sec:results} gives the results, and Section~\ref{sec:discussion} discusses their limits
and implications.

% =====================================================================================================
\section{Theory}\label{sec:theory}
\subsection{What the scanner measures}
The object is divided into voxels $j=1,\dots,J$ with activity $\lambda_j$ and attenuation coefficient $\mu_j$ at
511~keV. For a line $i$ through the scanner, $g_{ij}$ is the length of the line inside voxel $j$, and
\begin{equation}
\ell_i=\sum_j g_{ij}\,\mu_j
\label{eq:ell}
\end{equation}
is the attenuation line integral. Bold symbols denote the vectors $\blam=(\lambda_j)$, $\bmu=(\mu_j)$ and the matrix
$\G=(g_{ij})$.

\emph{Prompts.} A prompt coincidence is recorded when both 511~keV photons of an annihilation are detected. A
photon is detected when it deposits energy in the scintillator by Compton scattering or photoelectric absorption.
For an annihilation at position $x$ on line $i$, the two photons fly in opposite directions, from $x$ to the two
ends of the line, so the probability that both leave the object without interacting is
\begin{equation}
e^{-\int_{x}^{\mathrm{end}}\mu}\;e^{-\int_{\mathrm{start}}^{x}\mu}=e^{-\ell_i},
\label{eq:survival}
\end{equation}
the same for every $x$. The attenuation therefore multiplies the whole line, and the expected number of prompts on
line $i$ is the product of an attenuation factor $a_i$, the probability that both photons leave the object, and an
emission factor $p_i$, the expected number of annihilations along the line that would be detected without
attenuation,
\begin{equation}
\bar y_i = a_i\, p_i,\qquad a_i=e^{-\ell_i},\qquad p_i = c\sum_j h_{ij}\,\lambda_j .
\label{eq:prompt}
\end{equation} Without TOF, $h_{ij}=g_{ij}$; with TOF, $h_{ij}$ is $g_{ij}$
weighted by a Gaussian (width $\sigma$) centered on the measured position of the annihilation along the line. The
constant $c$ accounts for sensitivity and acquisition time.

\emph{DS events.} A DS event is recorded when a photon Compton-scatters in module B, depositing $E_B$, and the
scattered photon of energy $E'=511~\mathrm{keV}-E_B$ is detected in module C (Fig.~\ref{fig:concept}). Only these
two interactions of one photon are needed: the partner annihilation photon (A) does not have to be detected, so
every photon that scatters between two modules contributes, whether or not its partner is recorded. The expected
number of DS events on line $i$ (from B to C) is the product of three factors,
\begin{equation}
\bar y^{\mathrm{DS}}_i=n_{B}\;P_{B\to C}\;\exp\!\Big(-\sum_jg_{ij}\,\mu_j(E')\Big),
\label{eq:ds-full}
\end{equation}
where $n_B$ is the number of 511~keV photons that interact first in module B, $P_{B\to C}$ is the probability that such a photon
Compton-scatters in B towards C and is detected there, and the exponential is the probability that the scattered
photon crosses the object to C. We make two approximations. (i) \emph{Energy scaling}: at these energies Compton
scattering dominates the attenuation of tissue, so $\mu_j(E')\approx\kappa\,\mu_j(511~\mathrm{keV})$ with one ratio
$\kappa$ for all tissues; for bone, the larger photoelectric contribution makes this approximation less accurate. (ii) \emph{Uniform blank}: the first two factors depend
on the photon flux at B, on the Klein--Nishina cross-section and on the geometry of B and C. We approximate their
product $n_BP_{B\to C}$ by one unknown constant $\beta$ for all DS lines and test it in Section~\ref{sec:bias}. Unlike a CT blank scan, this blank includes the patient: $n_B$ contains the
attenuation before B, and only the attenuation along B$\to$C is excluded. Then
\begin{equation}
\bar y^{\mathrm{DS}}_i = \beta\, e^{-\kappa\,\ell_i},\qquad \kappa=\frac{\mu_{\mathrm{water}}(E')}{\mu_{\mathrm{water}}(511~\mathrm{keV})}.
\label{eq:ds}
\end{equation}
We use a single constant $\kappa$ for all DS events: the mean of
$\mu_{\mathrm{water}}(E')/\mu_{\mathrm{water}}(511~\mathrm{keV})$ over the measured DS events whose lines cross the
object, with $E'$ from the measured $E_B$ ($\kappa=1.47$--1.48 here; Section~\ref{sec:sel}). For measured data,
approximation (ii) is replaced by a measured or simulated blank (Section~\ref{sec:limits}). The DS model
\eqref{eq:ds} differs from the prompt model~\eqref{eq:prompt} in one respect: it contains the activity only
through the common factor $\beta$, not line by line.

\subsection{Why MLAA has crosstalk}
Both models become linear in the line integrals $\ell_i$ when they are written for the logarithms of the expected
counts. With $b=\ln\beta$,
\begin{equation}
\ln\bar y_i=\ln p_i-\ell_i ,\qquad \ln\bar y^{\mathrm{DS}}_i=b-\kappa\,\ell_i .
\label{eq:logmeans}
\end{equation}
A small change $(\delta\blam,\delta\bmu)$ of the parameters changes $p_i$ by $\delta p_i=c\sum_jh_{ij}\delta\lambda_j$
and $\ell_i$ by $\delta\ell_i=\sum_jg_{ij}\delta\mu_j$, so by~\eqref{eq:logmeans} it changes the expected prompts by
the relative amount
\begin{equation}
\frac{\delta\bar y_i}{\bar y_i}=\frac{\delta p_i}{p_i}-\delta\ell_i
=\frac{c\sum_jh_{ij}\,\delta\lambda_j}{c\sum_jh_{ij}\,\lambda_j}-\sum_jg_{ij}\,\delta\mu_j .
\label{eq:dprompt0}
\end{equation}
The prompt data cannot detect a change for which~\eqref{eq:dprompt0} vanishes on every line, i.e.,
$\delta p_i/p_i=\delta\ell_i$: the change of activity along each line is exactly compensated by the change of its
attenuation. Without TOF there are many such changes: this is the crosstalk of
MLAA~\cite{nuyts1999,berker2016}. With TOF,~\eqref{eq:prompt} holds separately for each TOF position $x$ along the
line, with $p_i(x)$, so $\delta p_i(x)/p_i(x)=\delta\ell_i$ must hold for every $x$. The right-hand side does not
depend on $x$, so the activity must change by the same factor everywhere: in the continuous limit the only solution is
$\delta\blam=\varepsilon\blam$ together with $\delta\ell_i=\varepsilon$ on every line, i.e., scaling the activity by
$e^{\varepsilon}$ and adding $\varepsilon$ to every line integral. This is the constant that TOF data cannot
determine~\cite{defrise2012,rezaei2012}. The DS events can break both ambiguities: by~\eqref{eq:logmeans} they respond
to $\delta\ell_i$ directly, on lines that do not depend on where the activity is.

\subsection{The DS-MLAA objective}
With the Poisson log-likelihood $L(\mathbf y;\bar{\mathbf y})=\sum_i\big(y_i\ln\bar y_i-\bar y_i\big)$, DS-MLAA
maximizes
\begin{equation}
\Phi(\blam,\bmu)=\underbrace{L\big(\mathbf y;\,\bar{\mathbf y}(\blam,\bmu)\big)}_{\text{prompts}}
 +\gamma\,\underbrace{L\big(\mathbf y^{\mathrm{DS}};\,\bar{\mathbf y}^{\mathrm{DS}}(\bmu)\big)}_{\text{DS events}} ,
\label{eq:obj}
\end{equation}
where $\mathbf y$ and $\mathbf y^{\mathrm{DS}}$ are the measured counts. For $\gamma=1$, $\Phi$ is the joint
log-likelihood of the two data sets, treated as independent; the weight $\gamma\ge0$ sets how much the DS events contribute, and
$\gamma=0$ gives MLAA (or TOF-MLAA). The weight is a choice of the estimator, not a property of the data.

\subsection{Algorithm}\label{sec:alg}
DS-MLAA maximizes~\eqref{eq:obj} by alternating two updates. \emph{Activity} ($\bmu$ fixed): the DS term does not
depend on $\blam$, so this is ordinary emission maximum likelihood with known attenuation, and we use one
maximum-likelihood expectation-maximization (MLEM) step~\cite{shepp1982}, with TOF weights when available (TOF-MLEM), over the measured prompt events $e$,
\begin{equation}
\lambda_j\leftarrow\frac{\lambda_j}{s_j}\sum_{e}\frac{h_{ej}}{\sum_k h_{ek}\lambda_k},\qquad
s_j=\sum_i g_{ij}\,a_i ,
\label{eq:lam}
\end{equation}
where the sensitivity $s_j$ includes the current attenuation. \emph{Attenuation} ($\blam$ fixed): from
\eqref{eq:prompt} and~\eqref{eq:ds}, $\partial\bar y_i/\partial\mu_j=-g_{ij}\bar y_i$ and
$\partial\bar y^{\mathrm{DS}}_i/\partial\mu_j=-\kappa g_{ij}\bar y^{\mathrm{DS}}_i$, so the gradient of
\eqref{eq:obj} is
\begin{equation}
\frac{\partial\Phi}{\partial\mu_j}=\sum_i g_{ij}\big(\bar y_i-y_i\big)+\gamma\kappa\sum_i g_{ij}\big(\bar
y^{\mathrm{DS}}_i-y^{\mathrm{DS}}_i\big).
\label{eq:grad}
\end{equation}
Where fewer events are measured than expected, $\mu_j$ increases. The curvature of $\Phi$ in $\bmu$ is
$-\G^{\top}\mathrm{diag}(\bar y_i+\gamma\kappa^2\bar y^{\mathrm{DS}}_i)\G$; replacing it by its standard separable
approximation, as in transmission tomography~\cite{lange1984,erdogan1999}, gives the update
\begin{equation}
\mu_j\leftarrow\Big[\mu_j+\frac{\partial\Phi/\partial\mu_j}
{\sum_i g_{ij}\,L_i\,\big(\bar y_i+\gamma\kappa^2\bar y^{\mathrm{DS}}_i\big)}\Big]_{0}^{\mu_{\max}},
\label{eq:mu}
\end{equation}
with $L_i=\sum_j g_{ij}$ the length of line $i$ in the FOV and $[\cdot]_0^{\mu_{\max}}$ a clip to
$[0,\mu_{\max}]$. Each outer iteration has one activity and four attenuation updates. The two scales are
$\beta=N_{\mathrm{DS}}/\sum_i e^{-\kappa\ell_i}$, with $N_{\mathrm{DS}}$
the number of measured DS events, re-estimated before each attenuation update; and
$c=N_{\mathrm p}/\sum_i a_i\sum_jh_{ij}\lambda_j$, with $N_{\mathrm p}$ the number of prompts, set once at the
first update and then kept (it is written $\alpha_{ab}$ in the results and figures). With the sum over all DS lines, $\beta$ would
maximize $\Phi$; our sum also contains
the sampled lines that leave the axial field of view (45\,\% of all sampled lines, with $\ell_i=0$), so $\beta$ is lower than the maximizer. A $3\times3\times3$ median
filter is applied to $\blam$ (keeping its total) and $\bmu$ after each iteration.

\subsection{Why the DS events remove the crosstalk}
The non-uniqueness of joint activity and attenuation estimation is well established: without TOF, activity and
attenuation crosstalk~\cite{nuyts1999}; TOF data determine the activity but the attenuation sinogram only up to a
global constant~\cite{defrise2012,rezaei2012}. We use the same framework and add one term: the DS events contribute
positive Fisher information along the directions that remain degenerate, as formalized in
Proposition~\ref{prop:ident} (Appendix~\ref{app:prop}).

The Fisher information measures how strongly the data respond to a small change
$(\delta\blam,\delta\bmu,\delta b)$ of the parameters. For Poisson data it is the expected count times the squared
relative change of the expected count, summed over all measurements. With
\eqref{eq:dprompt0} and the corresponding DS relation from~\eqref{eq:logmeans},
\begin{equation}
I=\underbrace{\sum_i\bar y_i\Big(\frac{\delta p_i}{p_i}-\delta\ell_i\Big)^{2}}_{\text{prompts}}
+\underbrace{\sum_i\bar y^{\mathrm{DS}}_i\big(\delta b-\kappa\,\delta\ell_i\big)^{2}}_{\text{DS events}} .
\label{eq:fisher}
\end{equation}
With TOF the prompt sum also runs over the TOF position. $I$ is a property of the data and does not depend on
$\gamma$. A change with $I=0$ cannot be detected, to first order, by any amount of data. The prompt term vanishes for the crosstalk
changes above; the DS term vanishes only if $\kappa\,\delta\ell_i=\delta b$, the same on every DS line.

Proposition~\ref{prop:ident} in Appendix~\ref{app:prop} shows that $I>0$ for every non-zero change
$(\delta\blam,\delta\bmu,\delta b)$, so that the solution is locally unique, under three assumptions on the voxels in
which $\blam$ and $\bmu$ are free (the support): (A1) the prompts determine the activity when the attenuation is
known; (A2) the DS lines determine the attenuation; and (A3) no attenuation change shifts all DS line integrals by
the same amount.

(A1) is the usual condition of emission tomography, and (A2) is expected to hold when the DS lines cross the object in enough
directions, as for a full-ring scanner in which photons scatter between modules all around the ring. (A3) holds when some DS lines
cross no voxel of the support, since their $\delta\ell_i$ is zero: with the object support known these are the many
DS lines that pass only through air, whose counts depend on $\beta$ alone. When the support is the whole FOV, (A3) is
not guaranteed a priori. In our reconstructions, no false attenuation appears outside the body (Section~\ref{sec:res-ident}), but this also
depends on the lines that leave the axial FOV in the sum of $\beta$ (Section~\ref{sec:alg}); with an analytically modeled blank, (A3) is not needed.

Physically, the DS events constrain the attenuation line integrals, including the overall level and the attenuation of
regions without activity, and the prompts then determine the activity. MLAA ($\gamma=0$) uses only the first term of
\eqref{eq:fisher}, for which the crosstalk changes (without TOF) and the scale change (with TOF) have $I=0$, or close to zero when
they can only be realized approximately on the voxel grid.

\subsection{Implementation}
The reconstruction is fully list-mode: every prompt and DS event is treated as its own line of response (LOR). The system matrix $\G$ uses Siddon path lengths, and the TOF matrix $\mathbf H$ is built per event, with the Gaussian TOF kernel truncated at $\pm3.5\sigma$. Sensitivity and expected counts use a fixed set of $3\times10^7$ LORs drawn continuously over the same ranges. To avoid division by zero, the sensitivity $s_j$ in~\eqref{eq:lam} is bounded below by $10^{-4}$ of the maximum geometric sensitivity. All matrix-vector products of~\eqref{eq:lam} and~\eqref{eq:mu} run as CUDA kernels on a single NVIDIA GH200 GPU. The DS term uses the same system matrix, so the prompt and DS terms of the numerator and of the denominator of~\eqref{eq:mu} can be added before the back projection, and DS-MLAA needs the same number of projections per iteration as MLAA. Our implementation back-projects the two terms separately for all methods; one iteration then takes approximately 0.5~s.

% =====================================================================================================
\section{Methods}\label{sec:methods}
\subsection{Scanner and simulation}\label{sec:sim}
We simulated the modular J-PET because its plastic scintillator has a low atomic number. At 511~keV the photons
interact predominantly by Compton scattering, and DS events are 2.8 times as frequent as unscattered prompts
(ICRP~110; Table~\ref{tab:sim}). In the same geometry the ratio is 0.23 for lutetium--yttrium oxyorthosilicate (LYSO) and 0.16
for bismuth germanate (BGO), although the DS yields per $10^3$ decays are higher: 4.8 (plastic), 7.1 (LYSO) and 5.3 (BGO). The triggerless
readout also records all interactions without a narrow energy window~\cite{moskal2021sciadv}, so multi-interaction
events are kept. Crystal scanners produce DS events too, but their energy window normally rejects them.

The simulations were run with GATE~10 (Geant4 Application for Tomographic
Emission, OpenGATE)~\cite{jan2004,sarrut2022} for the modular J-PET~\cite{moskal2021nema}, as
in earlier J-PET simulation studies~\cite{kowalski2018,tiwari2025}. The scanner is a single ring of modules, each
holding one layer of EJ-230 plastic scintillator strips. To record where a photon interacts along a strip, each strip is divided
along its length into short groups, and the digitizer sums the energy deposited in each group into one single.
Electrons are not tracked in the plastic: their energy is deposited at the photon interaction point. The source
emits back-to-back 511~keV photon pairs isotropically from the phantom activity, without positron range or
acollinearity. GATE stores the exact interaction times; the coincidence time resolution (CTR) of the strips, 490~ps full width at half
maximum (FWHM)~\cite{kacprzak2026}, is added when the events are read for reconstruction, as a Gaussian blur of each time. Table~\ref{tab:sim} lists all values.

\begin{table}[t]
\caption{Simulation, phantom, data and reconstruction parameters (defaults; varied values in Table~\ref{tab:studies})}
\label{tab:sim}
\centering\footnotesize
\setlength{\tabcolsep}{1.7pt}
\begin{tabular}{@{}ll@{}}
\toprule
\multicolumn{2}{@{}l}{\emph{Scanner and simulation}} \\
Modules & 24; centers at 38.19~cm, inner radius 37.0~cm \\
Strips per module & 13 EJ-230, $24\times6\times500$~mm$^3$ (50~cm FOV) \\
Segmentation, cut & 200 groups of 2.5~mm; 10~mm production cut \\
Activity, decays & 100~kBq; $10^8$ ($20\times5\times10^6$ seeds), 1000~s \\
Timing & CTR 490~ps FWHM ($\mathrm{CTR}/\sqrt2$ per single) \\
\midrule
\multicolumn{2}{@{}l}{\emph{Phantoms (radius; center; relative activity)}} \\
HCP cylinder & 15~cm, length 40~cm; water, activity 1 \\
Lung rod & 5.0~cm; $(-7,0)$~cm; 0.26~g/cm$^3$, 0.2 \\
Bone rod & 3.5~cm; $(+7,0)$~cm; cortical bone, 0 \\
Hot / cold rod & 2.5~cm; $(0,\pm7)$~cm; water, 4 / 0 \\
ICRP~110, 40~cm & heart 4.0, kidney 3.0, liver 2.2, blood 1.6, \\
 & muscle/skin 1.0, bone 0.8, adipose 0.5, lung 0.4 \\
\midrule
\multicolumn{2}{@{}l}{\emph{DS yield, ICRP~110 (EJ-230 / LYSO / BGO)}} \\
DS per prompt & 2.8 / 0.23 / 0.16 \\
DS per $10^3$ decays & 4.8 / 7.1 / 5.3 \\
\midrule
\multicolumn{2}{@{}l}{\emph{Data (HCP / ICRP~110)}} \\
Prompts & $1.23\times10^5$ / $1.69\times10^5$ \\
DS events (in used lines) & $4.7\times10^5$ / $4.8\times10^5$ ($\approx1.4\times10^5$ each) \\
Energy scale $\kappa$ & 1.479 / 1.472 \\
\midrule
\multicolumn{2}{@{}l}{\emph{Reconstruction}} \\
Voxels; support & 1.0~cm, $73\times73\times50$; whole FOV ($r\le35$~cm) \\
Used lines & radial coordinate $|s|<35$~cm, axial slope $<0.75$ \\
Iterations & 20 outer (1 $\blam$ + 4 $\bmu$ updates), $3^3$ median filter \\
Initialization & $\bmu^{(0)}=0$; $\blam^{(0)}=1$ in support, 0 outside \\
$\mu_{\max}$, $\gamma$ & 0.25~cm$^{-1}$; 10 (DS methods) or 0 \\
TOF kernel & $\sigma=3.12$~cm (CTR 490~ps) or none \\
\bottomrule
\end{tabular}
\end{table}

\subsection{Phantoms}
The heterogeneous cylindrical phantom (HCP) is a water cylinder with four rods along its axis: lung, cortical bone,
and a hot and a cold water rod. It tests low and high attenuation, and regions with and without activity. The
ICRP~110 (International Commission on Radiological Protection) adult reference phantom~\cite{icrp110} (adult male trunk) was given an FDG-like activity distribution.
Table~\ref{tab:sim} gives the geometry and relative activities.
The ground-truth activity and attenuation, $\blam^{\mathrm{true}}$ and $\bmu^{\mathrm{true}}$, were voxelized on the
reconstruction grids from the same label and activity images that GATE uses. The \emph{body} $\Omega$ is the set of voxels completely inside the phantom with $|z|\le17$~cm.

\subsection{Event selection and DS energy scale}\label{sec:sel}
\emph{Monte Carlo truth-based selection (all studies).} Events are identified from the simulation history, with
exact interaction positions, in the following steps.
\begin{enumerate}
\item \emph{Hits.} For each annihilation photon, the groups in which it deposits energy are listed in time order,
one entry per group. These are the photon's hits, and their number is its \emph{multiplicity}.
\item \emph{Phantom scatter.} Photons that Compton-scattered in the phantom are discarded.
\item \emph{Prompts.} A prompt is a pair of two photons from one annihilation, both of which reach the detector
without scattering in the phantom. Each photon may have several hits. From all pairs formed by one hit of each
photon that lie in different modules, the earliest pair in time is kept; normally this is the pair of the two first
hits. The prompt lies on the line between these two hits.
\item \emph{DS events.} Each annihilation photon with multiplicity $\ge2$ is examined on its own. If its first two
hits lie in different modules, it gives a DS event; if they lie in the same module, it is rejected. The first hit is
the scatter in module B, with deposited energy $E_B$, and the second is the detection in module C. The event lies on
the line B$\to$C. The partner photon need not be detected, so one annihilation can give a prompt, a DS event, both,
or two DS events.
\end{enumerate}
The DS events outnumber the prompts 3.8-fold (HCP) and 2.8-fold (ICRP~110). About $1.4\times10^5$ of them lie in the
lines used by the reconstruction, about as many as the prompts (Table~\ref{tab:sim}); in ICRP~110, about $1.9\times10^4$ of these have $|s|<20$~cm. A single energy scale $\kappa$
per data set is used for all DS events: the mean of $\mu_{\mathrm{water}}(E')/\mu_{\mathrm{water}}(511)$, with
$E'=511~\mathrm{keV}-E_B$, over the DS lines that cross the object, i.e., whose radial sinogram coordinate (the
distance of the line from the scanner axis in the transverse plane) satisfies $|s|<15$~cm for HCP and $|s|<20$~cm for
ICRP~110.

\emph{Spatial resolution (Section~\ref{sec:res-det}).} To include the J-PET spatial resolution, every interaction
position of the truth-based events is replaced by its measured value. The transverse position becomes the center of
the strip in which the interaction was registered; the axial position, which the scanner measures from the time difference at the two strip
ends, is blurred by a Gaussian. The strips have a cross-section of $24\times6$~mm$^2$ (radial $\times$ tangential),
so replacing a position by the strip center gives uniform errors with standard deviations of $24/\sqrt{12}=6.9$~mm
radially and $6/\sqrt{12}=1.7$~mm tangentially. The axial position is $z=v_{\mathrm{eff}}\,\Delta t/2$, where
$\Delta t$ is the difference of the times measured at the two strip ends and $v_{\mathrm{eff}}=12.13$~cm/ns is the
effective light speed in the strip~\cite{kacprzak2026}. With
$\sigma_{\Delta t}=\sqrt2\,\mathrm{CTR}/2.355=294$~ps, $\sigma_z=v_{\mathrm{eff}}\,\sigma_{\Delta t}/2=1.8$~cm.

\subsection{Reconstruction settings}
All methods share the same grid, iterations, filter and initialization (Table~\ref{tab:sim}); the reconstruction
support is the whole FOV, so no body mask is used, and $\alpha_{ab}$ is fixed after the first update. We used 20 iterations, by which the
attenuation scale of the DS methods converges (Fig.~\ref{fig:conv}). The four
methods differ only in whether TOF is used and whether the DS term is included. The DS weight was chosen from the
$\gamma$ study (Section~\ref{sec:res-param}), where the optimum is broad ($\gamma\approx5$--25), and kept fixed in
all other studies.

\subsection{Figures of merit}
Activity error: both images are first normalized to their mean in a reference region of interest (ROI) (HCP
background, ICRP~110 muscle), $\hat r_j=\hat\lambda_j/\hat\lambda_{\mathrm{ref}}$ and
$r_j=\lambda^{\mathrm{true}}_j/\lambda^{\mathrm{true}}_{\mathrm{ref}}$. The normalized root-mean-square error (NRMSE)
in the body $\Omega$ ($|\Omega|$ voxels) is
\begin{equation}
\mathrm{NRMSE}=\frac{\sqrt{\frac1{|\Omega|}\sum_{j\in\Omega}(\hat r_j-r_j)^2}}{\frac1{|\Omega|}\sum_{j\in\Omega}r_j}.
\label{eq:nrmse}
\end{equation} Attenuation error:
root-mean-square error (RMSE) of $\bmu$ against $\bmu^{\mathrm{true}}$ in the body (cm$^{-1}$). Attenuation scale: mean $\bmu$ divided by the mean of $\bmu^{\mathrm{true}}$, over all voxels with $\mu^{\mathrm{true}}>0.01$~cm$^{-1}$. Crosstalk: mean $\bmu$ in air ($\mu_{\mathrm{air}}$), at least two voxels from the body, within $|z|\le17$~cm and radius 30~cm. Noise: coefficient of variation (CoV) in a
uniform ROI (HCP background, ICRP~110 liver) and voxel standard deviation over noise realizations. In Fig.~\ref{fig:noisecounts}(a) bias is the RMS difference of the mean over realizations from the truth; bias and noise are relative to the mean true body value.

\subsection{Studies}
Table~\ref{tab:studies} lists the studies. Noise realizations are ten disjoint subsets of the events (every tenth
event), which are statistically independent Poisson data sets with one tenth of the counts; differences between
methods are tested with paired $t$-tests over the ten realizations.

\begin{table}[t]
\caption{Overview of the studies. All studies compare the four methods on both phantoms unless stated otherwise}
\label{tab:studies}
\centering\footnotesize
\setlength{\tabcolsep}{4pt}
\begin{tabular}{@{}lll@{}}
\toprule
Study & Varied & Section \\
\midrule
Main comparison & none & \ref{sec:res-main} \\
Convergence & 100 it., five $\bmu^{(0)}$, $\alpha_{ab}$ fixed/upd. & \ref{sec:res-ident} \\
Noise realizations & 10 disjoint splits, paired $t$-tests & \ref{sec:res-noise} \\
Count level & 1--100\,\% of the events, 3 seeds & \ref{sec:res-counts} \\
TOF resolution & CTR 200--1000~ps (TOF methods) & \ref{sec:res-tof} \\
Spatial resolution & J-PET position blur & \ref{sec:res-det} \\
DS weight, $\kappa$ & $\gamma$ 0.1--1000, DS only; $\kappa$ 1.2--1.6 & \ref{sec:res-param} \\
\bottomrule
\end{tabular}
\end{table}

% =====================================================================================================
\section{Results}\label{sec:results}
\subsection{Main comparison}\label{sec:res-main}
\begin{figure*}[t]
\centering
\includegraphics[width=0.76\textwidth]{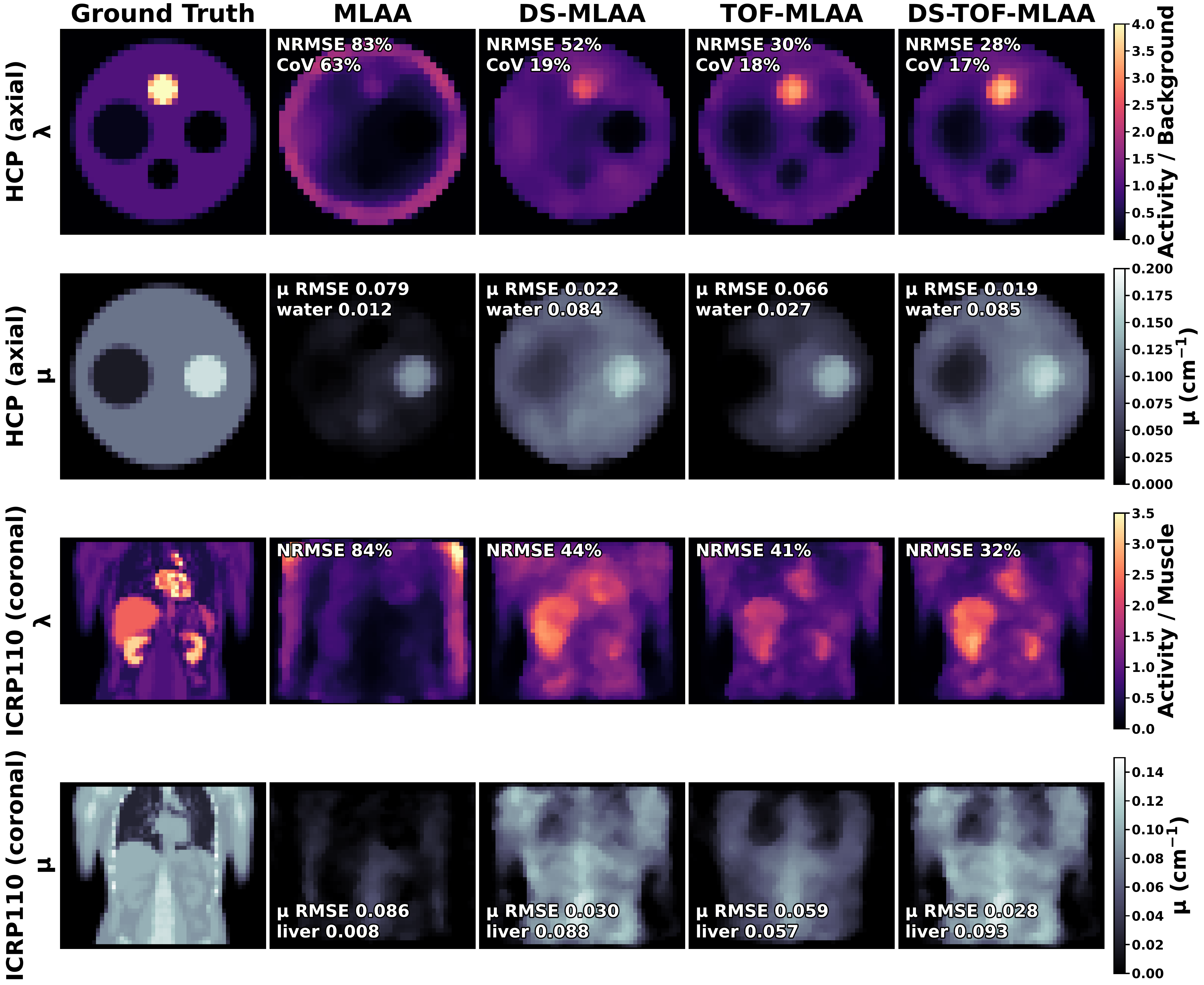}
\caption{Reconstructed activity $\lambda$ and attenuation $\mu$ of the four methods after 20 iterations, with the ground
truth. Rows: HCP axial slice ($z=0$) and ICRP~110 coronal slice ($y=+3$~cm). Activity is normalized to the
reference ROI (HCP background, ICRP~110 muscle). Insets: body NRMSE of $\lambda$ (HCP also its CoV in the background; see Table~\ref{tab:main} for both phantoms); body RMSE of
$\mu$ and mean $\mu$ in water (HCP) or liver (ICRP~110), in cm$^{-1}$}
\label{fig:main}
\end{figure*}

Fig.~\ref{fig:main} compares the four methods. MLAA fails on both phantoms: the activity shows the typical bright
rim and missing inserts, and the attenuation is close to zero (scale 0.09--0.16). DS-MLAA recovers both images without TOF.
TOF-MLAA lowers the activity error but underestimates the attenuation (scale 0.29--0.38), and adding DS to it (DS-TOF-MLAA)
gives the lowest activity and attenuation errors.

Table~\ref{tab:main} gives the numbers. The DS events lower the attenuation RMSE of MLAA by factors of 3.6 (HCP) and 2.9
(ICRP~110) and raise the attenuation scale from 0.09--0.16 to 0.78--0.85. Eroding the body ROI by two voxels raises the scale of the DS methods
to 0.96--0.98 (HCP) and 0.93--0.95 (ICRP~110) at convergence (Fig.~\ref{fig:conv}).

\begin{table}[t]
\caption{Quantitative comparison after 20 iterations (body ROI; best value in bold; for the $\mu$ scale, the
value closest to 1)}
\label{tab:main}
\centering\footnotesize
\begin{tabular}{@{}llcccc@{}}
\toprule
 & Method & $\lambda$ NRMSE & CoV & $\mu$ RMSE & $\mu$ scale \\
 & & (\%) & (\%) & (cm$^{-1}$) & \\
\midrule
\multirow{4}{*}{HCP} & MLAA        & 82.8 & 63.1 & 0.079 & 0.16 \\
                     & DS-MLAA     & 52.0 & 19.4 & 0.022 & \textbf{0.85} \\
                     & TOF-MLAA    & 30.5 & 17.5 & 0.066 & 0.29 \\
                     & DS-TOF-MLAA & \textbf{27.9} & \textbf{16.6} & \textbf{0.019} & \textbf{0.85} \\
\midrule
\multirow{4}{*}{ICRP~110} & MLAA        & 84.1 & 35.9 & 0.086 & 0.09 \\
                      & DS-MLAA     & 44.4 & \textbf{15.5} & 0.030 & 0.78 \\
                      & TOF-MLAA    & 41.4 & 15.6 & 0.059 & 0.38 \\
                      & DS-TOF-MLAA & \textbf{32.2} & 16.9 & \textbf{0.028} & \textbf{0.79} \\
\bottomrule
\end{tabular}
\end{table}

\subsection{Boundary, scale and convergence}\label{sec:res-ident}
\begin{figure*}[t]
\centering
\includegraphics[width=0.74\textwidth]{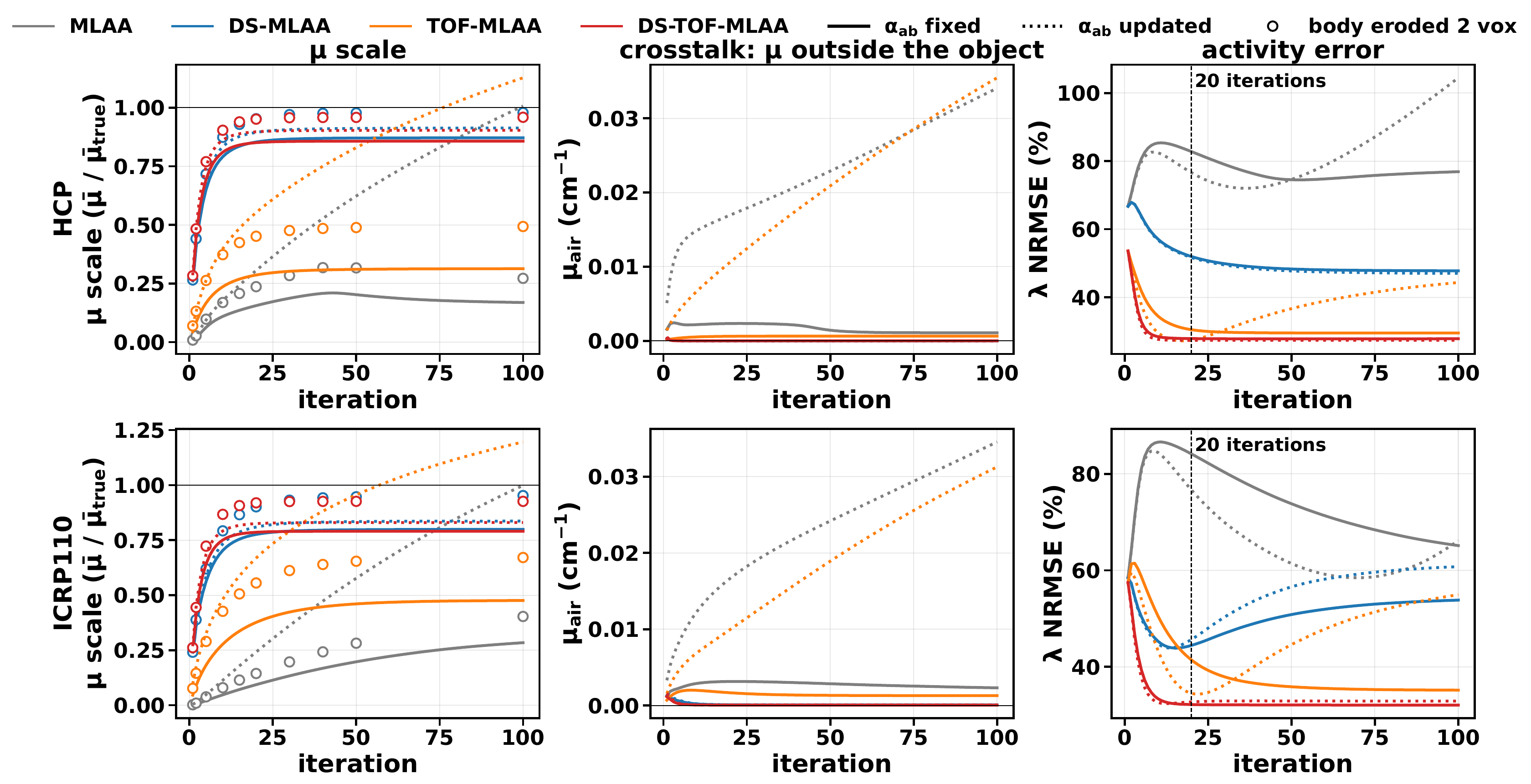}
\caption{Convergence over 100 iterations for HCP (top) and ICRP~110 (bottom). Left: attenuation scale (mean $\mu$ in the
body relative to the truth; circles: body eroded by two voxels). Middle: mean $\mu$ outside the object
($\mu_{\mathrm{air}}$), a measure of crosstalk. Right: activity NRMSE. Solid lines: prompt scale $\alpha_{ab}$ fixed;
dotted lines: $\alpha_{ab}$ re-estimated in every update. The vertical line marks the 20 iterations used in the
other studies}
\label{fig:conv}
\end{figure*}

To separate slow convergence from the degeneracy of Section~\ref{sec:theory}, Fig.~\ref{fig:conv} shows 100 iterations. With DS the attenuation scale converges within
20 iterations (change $\le0.03$ up to iteration 100), and no attenuation appears outside the object, whether or not $\alpha_{ab}$ is
re-estimated. Without DS the scale stays between 0.09 and 0.48 with $\alpha_{ab}$ fixed; when $\alpha_{ab}$ is re-estimated in every update it
drifts without converging, while false attenuation builds up outside the object.

In HCP, MLAA and TOF-MLAA reach scales of 0.17 and 0.31 at iteration 100 with $\alpha_{ab}$ fixed.
With $\alpha_{ab}$ re-estimated, their scales drift from 0.31 to 1.01 and from 0.55 to 1.13 between iterations 20
and 100, and $\mu_{\mathrm{air}}$ rises up to 0.036~cm$^{-1}$. The DS methods keep
$\mu_{\mathrm{air}}\le10^{-4}$~cm$^{-1}$ in both cases.

\begin{figure*}[!t]
\centering
\includegraphics[width=0.74\textwidth]{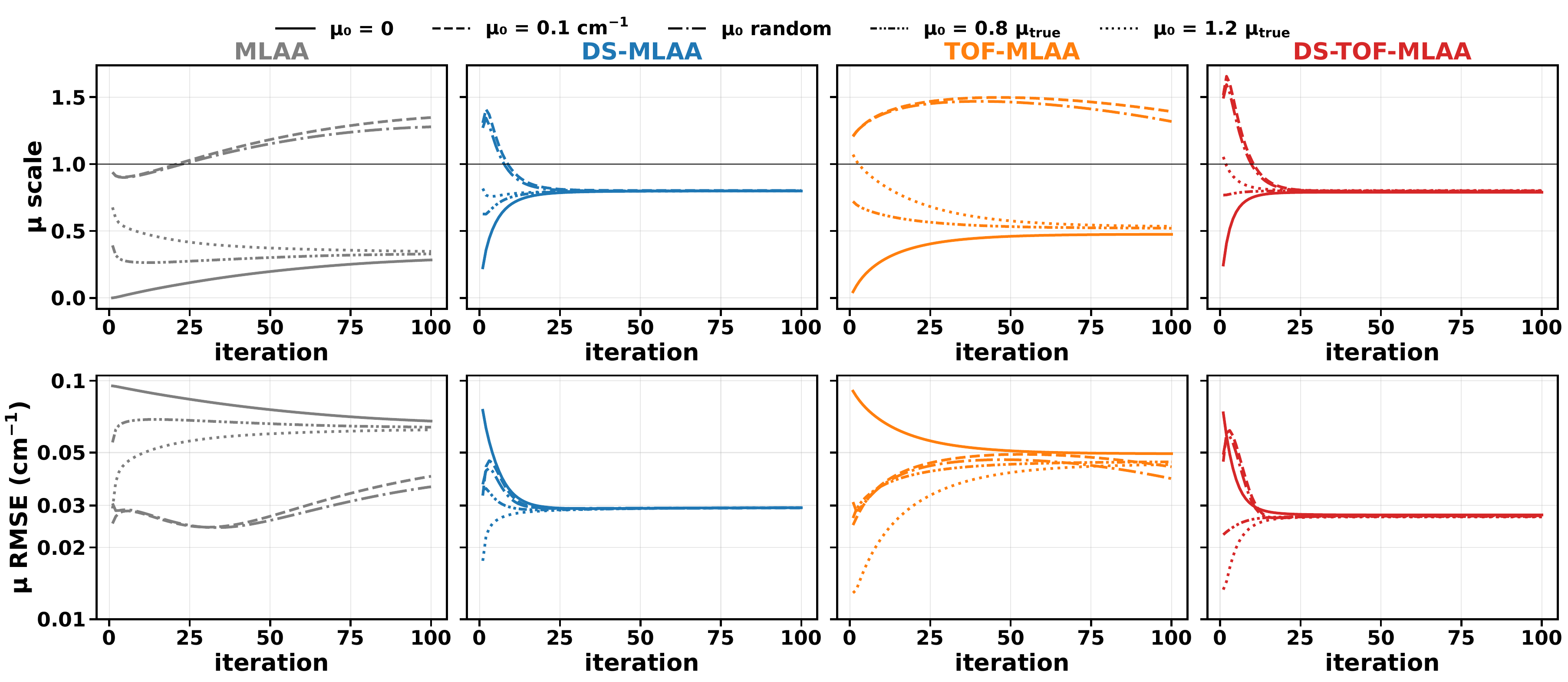}
\caption{Dependence on the initial attenuation map: attenuation scale (top) and attenuation RMSE (bottom, logarithmic axis) over
100 iterations for five initial attenuation maps $\bmu^{(0)}$: zero; uniform 0.1~cm$^{-1}$; random, drawn uniformly
in $[0,0.2]$~cm$^{-1}$ in each voxel of the reconstruction support; $0.8\,\bmu^{\mathrm{true}}$; and
$1.2\,\bmu^{\mathrm{true}}$, with $\bmu^{\mathrm{true}}$ the ground truth (ICRP~110). With DS all starts converge to the same attenuation; without DS the result depends on the start}
\label{fig:init}
\end{figure*}

The dependence on the initial attenuation map confirms this (Fig.~\ref{fig:init}). From five different $\bmu^{(0)}$, DS-MLAA and
DS-TOF-MLAA converge to the same attenuation, whereas MLAA and TOF-MLAA end at solutions that depend on the start.
With the whole FOV as support, the DS events fix the attenuation outside and at the edge of the activity without a
body mask, consistent with Proposition~\ref{prop:ident}.

After 100 iterations (ICRP~110), the attenuation scale ranges from 0.28 to 1.35 for MLAA and from 0.48 to 1.39 for
TOF-MLAA depending on $\bmu^{(0)}$, whereas DS-MLAA and DS-TOF-MLAA stay within 0.79--0.80. Without TOF, the activity error of DS-MLAA in ICRP~110 rises again after about 20 iterations, from 44\,\% to
54\,\% at iteration 100, while its attenuation RMSE changes by less than 0.001~cm$^{-1}$. The gap to MLAA in activity error shrinks from about
40 to about 11 points over the same range (Fig.~\ref{fig:conv}).

\subsection{Noise realizations}\label{sec:res-noise}
\begin{figure*}[t]
\centering
\begin{minipage}[t]{0.495\textwidth}\centering
\includegraphics[width=\linewidth]{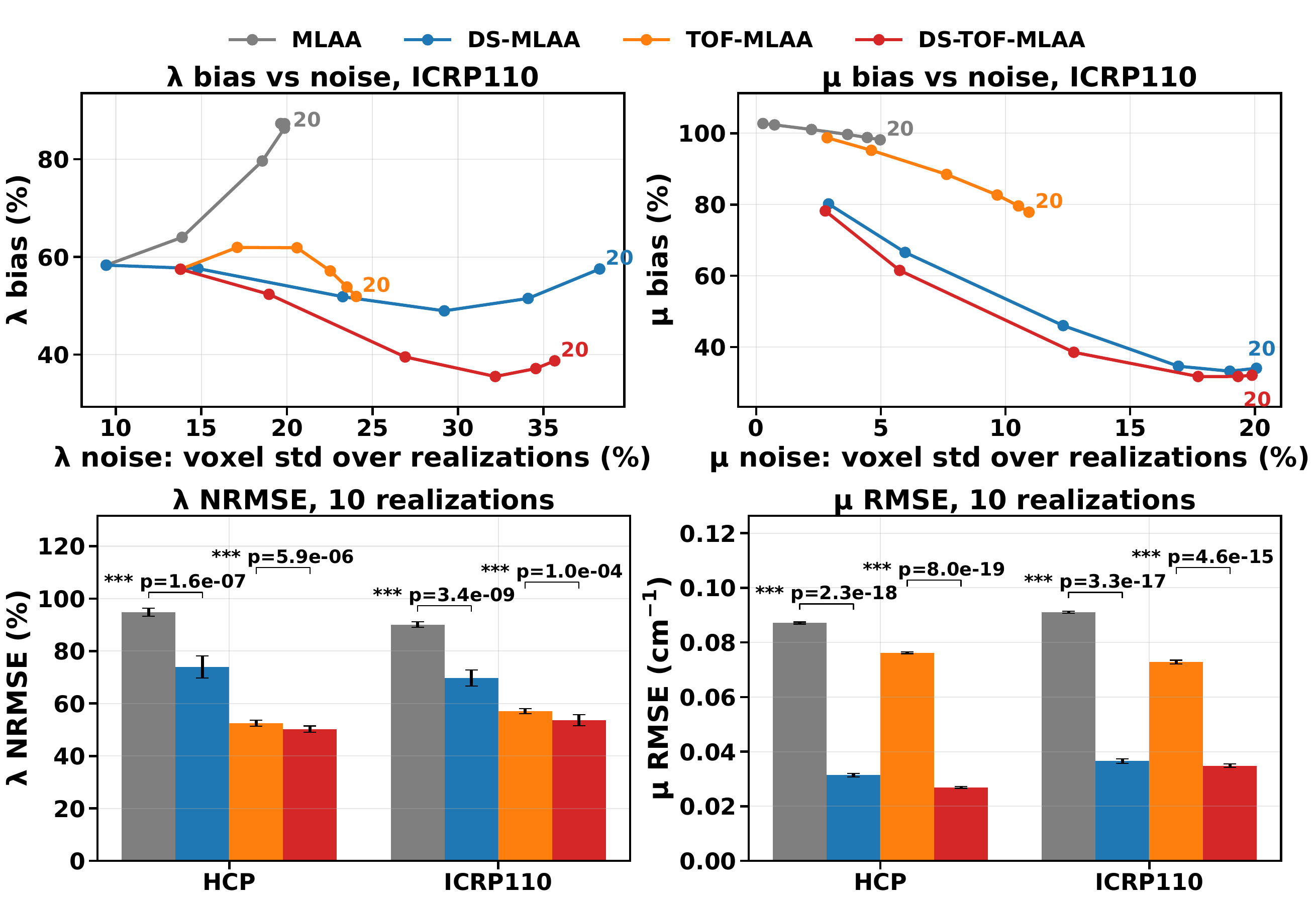}\\[-1pt]
{\footnotesize (a)}
\end{minipage}\hfill
\begin{minipage}[t]{0.495\textwidth}\centering
\includegraphics[width=\linewidth]{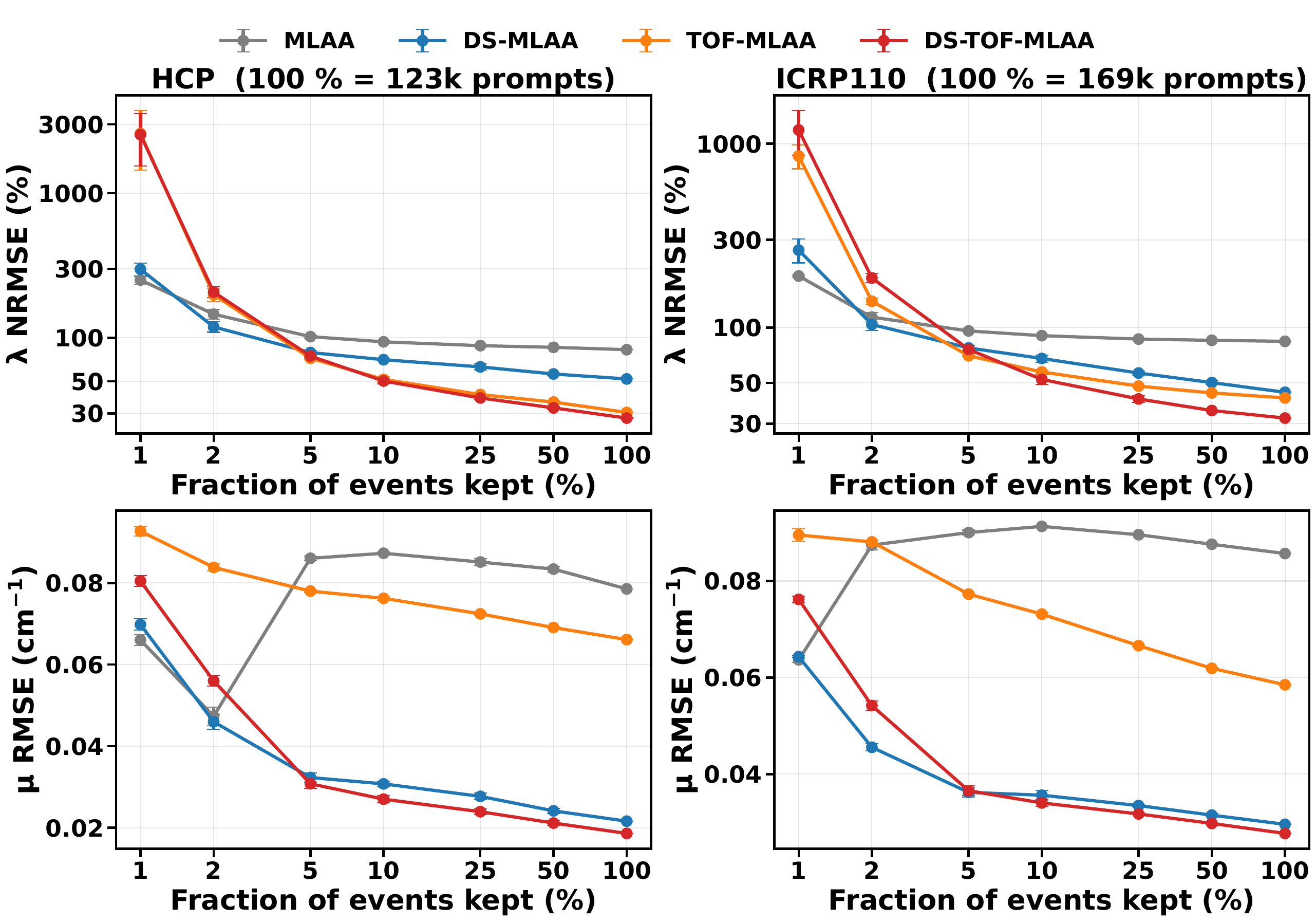}\\[-1pt]
{\footnotesize (b)}
\end{minipage}
\caption{(a) Results over ten independent noise realizations. Top: bias versus noise of $\lambda$ and $\mu$ over
iterations 1--20 (ICRP~110; the last point is iteration 20). Bottom: activity NRMSE and attenuation RMSE after 20
iterations (mean $\pm$ standard deviation) for both phantoms, with paired $t$-tests of each DS method against its
counterpart without DS. (b) Effect of the count level: activity NRMSE (logarithmic axis) and attenuation RMSE versus
the fraction of the prompts and DS events kept, for HCP (left) and ICRP~110 (right); mean $\pm$ standard deviation over three random
thinnings}
\label{fig:noisecounts}
\end{figure*}

The advantage of the DS events persists over ten independent noise realizations (Fig.~\ref{fig:noisecounts}(a)). With and without TOF, DS lowers
both the attenuation and the activity error, and the bias--noise curves show that it lowers the attenuation bias at every noise level.

Without TOF, DS reduces the attenuation RMSE from 0.087 to 0.031~cm$^{-1}$ (HCP) and from 0.091 to
0.037~cm$^{-1}$ (ICRP~110), and the activity NRMSE from 95 to 74\,\% and from 90 to 70\,\%. With TOF, the
attenuation RMSE falls from 0.076 to 0.027 and from 0.073 to 0.035~cm$^{-1}$, and the activity NRMSE by 2--4 points.
All differences are significant ($p<2\times10^{-4}$, paired $t$-test; attenuation $p<10^{-14}$).

\subsection{Count level}\label{sec:res-counts}
At lower counts (Fig.~\ref{fig:noisecounts}(b)), the DS methods keep their
attenuation advantage down to
5\,\% of the counts ($6\times10^3$ prompts, HCP: RMSE 0.032 vs.\ 0.086~cm$^{-1}$ for MLAA); the breakdown occurs at
1--2\,\%. The activity error of DS-TOF-MLAA is below that of TOF-MLAA from 10\,\% of the counts upward.

\subsection{TOF resolution}\label{sec:res-tof}
The attenuation RMSE of DS-TOF-MLAA changes by at most 0.0011~cm$^{-1}$ over the tested timing resolutions, while that of TOF-MLAA stays above 0.056~cm$^{-1}$ at every CTR.

In ICRP~110 the DS-MLAA activity error falls below that of TOF-MLAA for CTR above about 700~ps.

\subsection{Detector spatial resolution}\label{sec:res-det}
The results so far use exact positions. Applying the J-PET spatial resolution to all events (Section~\ref{sec:sel}) raises the attenuation RMSE of the DS methods to at most 0.033~cm$^{-1}$, against at least 0.060~cm$^{-1}$ for MLAA
and TOF-MLAA. The attenuation RMSE of every method rises by at most
$3.4\times10^{-3}$~cm$^{-1}$ and the activity NRMSE by at most 2.5 points, so the benefit of the DS events is
preserved at the resolution of the J-PET detector.

\subsection{DS weight and energy scale}\label{sec:res-param}
Two parameters remain. The activity and attenuation errors decrease as soon as $\gamma>0$, with a minimum at $\gamma=5$--25. Above $\gamma=25$ they rise again, and for $\gamma\to\infty$ the attenuation is determined by the noisier
DS events alone (attenuation RMSE 0.036--0.037~cm$^{-1}$). Over $\kappa=1.2$--1.6, the activity NRMSE changes by at
most 4.1 points; the attenuation error decreases
for an assumed $\kappa$ below the value from the data.

% =====================================================================================================
\section{Discussion}\label{sec:discussion}
\subsection{From a non-unique to a locally unique solution}
The results support both claims in the title. \emph{The global scale ambiguity is resolved}: TOF data
determine the attenuation only up to a constant~\cite{defrise2012}, so TOF-MLAA either underestimates the
attenuation scale or lets it drift, whereas DS-TOF-MLAA holds it stable at 0.78--0.86 of the truth. \emph{The crosstalk is
resolved}: without TOF, MLAA collapses the attenuation and moves activity to the object edge, whereas DS-MLAA
recovers both images and leaves no attenuation outside the object (Figs.~\ref{fig:main}--\ref{fig:init}). Section~\ref{sec:bias} discusses the remaining bias.

What changes with the DS events is the nature of the problem, not only the size of the errors. Without the DS
events, the reconstructed attenuation depends on the initial attenuation map. With the DS events, all five initial
maps end at the same attenuation (Fig.~\ref{fig:init}). The solution becomes a property of the data rather than of the
initialization, and it needs no body mask, no prior on the tissue values and no external scale. This is consistent with
Proposition~\ref{prop:ident} and is required to run joint reconstruction unattended on patient data.

\subsection{Impact for attenuation correction}
Emission-based attenuation correction removes the need for a second modality where it is a burden. CT adds
radiation dose, which matters most for pediatric patients and repeated follow-up~\cite{huang2009,pearce2012}. MR-derived maps
are less accurate in bone and lung~\cite{berker2016}, and motion between the two scans misregisters the attenuation
map~\cite{gould2007}. For scanners built without CT, such as stand-alone or total-body
designs~\cite{moskal2020petclin,moskal2021nema}, it provides the attenuation correction from the scan itself.

The results have a practical consequence for non-TOF scanners, where MLAA relies on prior knowledge. Without timing information, DS-MLAA estimates the attenuation with an
RMSE of 0.022--0.030~cm$^{-1}$, against 0.019--0.028~cm$^{-1}$ for DS-TOF-MLAA; TOF lowers the activity NRMSE from 44--52 to 28--32\,\% (Table~\ref{tab:main}). DS-MLAA may offer joint estimation on non-TOF systems, such as many BGO scanners, provided their DS events are recorded; this remains to be tested.

\subsection{Time of flight and DS events are complementary}
TOF localizes the activity along each line and so determines the activity, but it leaves the global attenuation
constant open~\cite{defrise2012}; the DS events fix exactly this constant. With both, the attenuation RMSE changes by at most 0.0011~cm$^{-1}$ between 200 and 1000~ps and stays below half that of
TOF-MLAA. A shorter CTR lowers
the activity error. This relaxes the timing requirements for detector design: a scanner with a CTR of up to
1000~ps can estimate the attenuation from its own data.

\subsection{Implications for scanner design}
In plastic scintillators, with their low
atomic number, photons scatter between modules: we found 2.8--3.8 DS events per prompt in our simulation
(Section~\ref{sec:sel}). In the feasibility study~\cite{tiwari2025}, which used a different event selection, DS events
were about half of the recorded coincidences. With LYSO or BGO in the same
geometry the ratio drops to 0.23 and 0.16, but the number of DS events per $10^3$ decays is 7.1 and 5.3, against 4.8 in plastic (Table~\ref{tab:sim}); crystal scanners discard them with a narrow energy window. Two
design choices therefore decide whether the method can be used: recording multi-interaction events rather than
rejecting them, as the triggerless J-PET readout does~\cite{moskal2021sciadv}, and keeping the energy of the first
interaction, from which $E'$ and $\kappa$ follow. Both favor plastic-scintillator and other low-$Z$ total-body
designs, where attenuation correction from the emission data could be part of the scanner concept. Comparing crystal and plastic scanners will be the subject of future work.

\subsection{Remaining bias, energy scale and DS weight}\label{sec:bias}
The DS methods still underestimate the mean attenuation of the body by 15--22\,\%. This is consistent with partial volume at
the body edge: eroding the body by two voxels raises the scale to 0.93--0.98 at convergence
(Fig.~\ref{fig:conv}). An assumed $\kappa$ below the value from the data lowers the attenuation error, while the
activity NRMSE changes by at most 4.1 points: a smaller $\kappa$ raises the estimated $\bmu$ for the
same DS data and so partly counters the partial-volume underestimation, a compensation of two biases rather than a
better energy model. Small,
low-attenuation regions such as the lung are overestimated, as expected from partial volume at 1~cm voxels, and
activity-to-attenuation crosstalk remains in the hot HCP rod (mean $\mu$ 0.065--0.082 against 0.096~cm$^{-1}$; Fig.~\ref{fig:main}). The attenuation RMSE falls from 0.079--0.086 to 0.044--0.045~cm$^{-1}$ already at $\gamma=1$ (without TOF), varies by at most 0.003~cm$^{-1}$ over $\gamma=5$--25 in both phantoms, and is lower there than for the
attenuation from the DS events alone (not shown).

\subsection{Limitations and outlook}\label{sec:limits}
This study is based on simulations. Prompts and DS events were identified from Monte Carlo truth, without
phantom scatter or random coincidences. Only the detector spatial resolution was modeled, not the energy resolution, so $\kappa$ was computed from exact $E_B$; with the J-PET resolution (23\,\% FWHM at 200~keV~\cite{moskal2014single}), $\kappa$ would be only 0.3\,\% higher (1.484 for HCP, 1.477 for ICRP~110). No energy-deposit threshold
was applied; 93\,\% of the DS events with $|s|<20$~cm (ICRP~110) deposit less than 74~keV in the second module, and a
30~keV threshold would keep 57\,\% of them. The DS blank is not uniform: it varies by 9\,\% through the body and is 2.9 times higher near the
FOV edge. An analytically modeled, line-dependent blank without $\beta$ lowers the attenuation RMSE for ICRP~110 and leaves it
unchanged for HCP (not shown). Scatter and randoms correction and an energy-resolved $\kappa$ are the next steps, followed by measurements with the modular and total-body J-PET.

\section{Conclusion}
Joint reconstruction of activity and attenuation suffers from crosstalk and an undetermined scale. We added
detector-scatter events to it as a second likelihood term.
Under the assumptions of Proposition~\ref{prop:ident}, this makes activity and attenuation locally identifiable,
including the attenuation outside the activity and the global scale. In GATE simulations of the modular J-PET,
DS-MLAA converged to the same attenuation from five initial maps and left no
attenuation in air, and DS-TOF-MLAA removed the scale drift of TOF-MLAA. In our simulations of the plastic-scintillator J-PET, DS events
outnumbered prompts 2.8--3.8-fold. For such scanners, DS-MLAA offers attenuation correction from emission data alone.

\appendices
\section{Local identifiability}\label{app:prop}
The following notation is used: $\G_{\mathrm{DS}}$ contains the rows of $\G$ that belong to DS lines, $\mathbf H$ is the matrix $(c\,h_{ij})$ of
the prompt lines with $\bar y_i>0$, and $\mathbf 1$ is the vector of ones. All three assumptions below concern the
voxels in which $\blam$ and $\bmu$ are free (the support).

\begin{proposition}\label{prop:ident}
Assume that (A1) the prompts determine the activity when the attenuation is known: $\mathbf H\,\delta\blam=0$
implies $\delta\blam=0$; (A2) the DS lines determine the attenuation: $\G_{\mathrm{DS}}\delta\bmu=0$ implies
$\delta\bmu=0$; and (A3) no attenuation change shifts all DS line integrals by the same amount:
$\G_{\mathrm{DS}}\delta\bmu=t\,\mathbf 1$ implies $t=0$. Then, within the model~\eqref{eq:prompt}--\eqref{eq:ds},
$I>0$ for every non-zero change $(\delta\blam,\delta\bmu,\delta b)$: the solution is locally unique, the joint
problem has no degenerate directions~\cite{rothenberg1971}, and the Cram\'er--Rao bound of any ROI mean of $\bmu$ is finite, though not necessarily small.
\end{proposition}

\begin{proof}
Both terms of~\eqref{eq:fisher} are sums of squares, so $I=0$ requires each square to vanish. The DS term gives
$\kappa\,\delta\ell_i=\delta b$ on every DS line, i.e., $\G_{\mathrm{DS}}\delta\bmu=(\delta b/\kappa)\,\mathbf 1$.
By (A3) $\delta b=0$, so $\G_{\mathrm{DS}}\delta\bmu=0$ and $\delta\bmu=0$ by (A2). Then $\delta\ell_i=0$ on all
lines, the prompt term gives $\delta p_i=0$, i.e., $\mathbf H\delta\blam=0$, and $\delta\blam=0$ by (A1).
\end{proof}

\section*{Acknowledgment}
The authors thank Prof.~Johan Nuyts, Dr.~Ahmadreza Rezaei and Prof.~Georg Schramm (Nuclear Medicine and Molecular
Imaging, KU Leuven, Belgium) for fruitful discussions at several conferences: J.~Nuyts on the methodology and the
origin of the activity--attenuation crosstalk, A.~Rezaei on the design of the study, and G.~Schramm on the impact of
object scatter.

\section*{Data availability}
The code and the simulated data are available from the corresponding author upon reasonable request.

\bibliographystyle{IEEEtran}
\bibliography{refs}
\end{document}